\pdfoutput=1
\PassOptionsToPackage{bookmarks=false,colorlinks=true,linkcolor=BrickRed,urlcolor=MidnightBlue,filecolor=green,citecolor=BrickRed,pdfstartview=FitV,hyperfootnotes=false,pdftitle={Linearization instability in electric Carroll gravity},pdfauthor={Arjun Bagchi, Daniel Grumiller, Luciano Montecchio, Ashish Shukla, Pushkar Soni},pdfsubject={Linearization instability in electric Carroll gravity},pdfkeywords={Linearization instability, electric Carroll gravity},bookmarksopen=true}{hyperref}
\documentclass[aps,prl,10pt,twocolumn,preprintnumbers,superscriptaddress,amsmath,amssymb]{revtex4-2}

\usepackage{graphicx,bm,braket,mathrsfs,orcidlink,pgfplots}
\usepackage[usenames,dvipsnames]{xcolor}
\usepackage[normalem]{ulem}
\usepackage{tikz}
\usepackage{booktabs}
\usetikzlibrary{decorations.pathmorphing,backgrounds,calc,shapes,arrows,shapes.misc,shadows}
\tikzset{cross/.style={cross out, draw=black, minimum size=2*(#1-\pgflinewidth), inner sep=0pt, outer sep=0pt}, cross/.default={1pt}}
\usepgfplotslibrary{fillbetween}
\pgfplotsset{compat=1.18}

\DeclareMathOperator{\extdm}{d}
\newcommand{\extd}{\extdm\!}

\def\m{\mu}
\def\n{\nu}

\def\z{\zeta}

\begin{document}


\preprint{TUW-26-07}

\def\mytitle{Linearization instability in electric Carroll gravity}
\title{\mytitle}

\author{\orcidlink{0000-0002-6481-5933}Arjun Bagchi}
\email{abagchi@iitk.ac.in}
\affiliation{%
Indian Institute of Technology Kanpur, Kanpur 208016, Uttar Pradesh, India
}

\author{\orcidlink{0000-0001-7980-5394}Daniel Grumiller}
\email{grumil@hep.itp.tuwien.ac.at}
\affiliation{%
Institute for Theoretical Physics, TU Wien, Wiedner Hauptstrasse 8–10/136, A-1040 Vienna, Austria
}

\author{\orcidlink{0000-0003-2996-069X}Luciano Montecchio}
\email{luciano.montecchio@tuwien.ac.at}
\affiliation{%
Institute for Theoretical Physics, TU Wien, Wiedner Hauptstrasse 8–10/136, A-1040 Vienna, Austria
}

\author{\orcidlink{0000-0002-4315-3424}Ashish Shukla}
\email{ashish.shukla@saha.ac.in}
\affiliation{%
Saha Institute of Nuclear Physics, 1/AF Bidhan Nagar, Kolkata 700064, India
}
\affiliation{%
Homi Bhabha National Institute, Training School Complex, Anushakti Nagar, Mumbai 400094,
India
}

\author{\orcidlink{0009-0001-8514-0859}Pushkar Soni}
\email{pushkars21@iitk.ac.in}
\affiliation{%
Indian Institute of Technology Kanpur, Kanpur 208016, Uttar Pradesh, India
}

\begin{abstract}
We demonstrate a linearization instability in electric Carroll gravity. Around backgrounds with vanishing extrinsic curvature, the linearized theory exhibits an additional spurious degree of freedom absent in the full nonlinear theory. A Hamiltonian analysis reveals the origin of this discrepancy: the scalar Hamiltonian constraint becomes trivial at linear order. We explicitly identify linearized solutions that cannot be extended to solutions of the full nonlinear theory. By contrast, around a Carroll--Kasner background, the degree-of-freedom count agrees with that of the full theory.
\end{abstract}

\maketitle




\section{Introduction}
\label{sec:1}

The linearized equations of general relativity famously admit gravitational waves as solutions. First predicted by Einstein in 1916, these ripples in the fabric of spacetime were directly detected in 2015. Their detection has ushered us into the era of gravitational wave astronomy, allowing us to probe fundamental properties of exotic objects such as neutron stars and black holes. More generally, linearizing a theory about an exact solution can reveal its propagating degrees of freedom, stability properties, causal structure, and the well-posedness of the initial value problem, and may provide the starting point for perturbation theory and quantization. 

In this Letter we study the linearization of Carroll gravity, the ultra-relativistic limit of general relativity. Carrollian symmetries arise as a singular limit of relativistic symmetries in which the speed of light $c$ is taken to zero \cite{LevyLeblond1965,Gupta1966}. In this limit, local light-cones collapse and the causal structure becomes ultra-local: spatially separated points cease to communicate through finite-speed propagation, unless they are tachyon-like ``swiftons'' \cite{Ecker:2024czx}. Despite this degenerate causal structure, Carrollian symmetries have a rich geometric and dynamical realization, with applications ranging from the study of null hypersurfaces and asymptotic symmetries of spacetime to non-Lorentzian field theories and flatspace holography, see \cite{Bagchi:2025vri,Ruzziconi:2026bix} and Refs.~therein. Ultra-relativistic matter effectively lives on a null hypersurface and inherits its Carrollian symmetries \cite{Bagchi:2023ysc, Bagchi:2023rwd}. 

Carroll-invariant theories of gravity have attracted considerable interest lately, both as a setting in which to explore non-Lorentzian geometry and as a framework for understanding gravitational dynamics in this regime \cite{Henneaux:1979vn,Dautcourt:1997hb,Hartong:2015xda,Bergshoeff:2016soe,Bergshoeff:2017btm,Gomis:2019nih,Grumiller:2020elf,Gomis:2020wxp,Gallegos:2020egk,Guerrieri:2021cdz,Henneaux:2021yzg,Perez:2021abf,Hansen:2021fxi,Figueroa-OFarrill:2022mcy,Campoleoni:2022ebj,Sengupta:2022rbd,Ecker:2023uwm,Ciambelli:2023tzb,Musaeus:2023oyp,Pekar:2024ukc,Oling:2024vmq,March:2024zck,Ciambelli:2025unn,Concha:2025vhd,Bhattacharya:2026sla,Ahmadi-Jahmani:2026ewl,Dedeoglu:2026dju,Niedermaier:2026ljp}. There are, however, inequivalent ways of taking the Carroll limit of general relativity, leading to what are commonly called ``electric'' and ``magnetic'' Carroll gravity theories \cite{Henneaux:2021yzg,Sengupta:2022rbd,Campoleoni:2022ebj,Pekar:2024ukc}. These limits arise from different consistent scalings of the canonical variables in the ultra-relativistic contraction and lead to distinct Carroll-invariant gravitational theories. Roughly speaking, the electric theory retains the kinetic part of the gravitational dynamics, whereas the magnetic theory is dominated by spatial-curvature contributions. 

A central feature of gravity is that its dynamics is constrained by gauge symmetries \cite{Dirac:1958sc,Arnowitt:1962hi,Henneaux:1992}. Consequently, the physical content of a theory cannot in general be inferred from its equations of motion alone, but depends crucially on the structure of its constraints. This makes perturbation theory potentially subtle: linearizing a constrained theory about a particular background can change the rank or even the form of its constraints, thereby altering the apparent number of physical degrees of freedom. This can either lead to spurious gauge redundancies or spurious physical degrees of freedom.

Such a mismatch is related to the phenomenon of ``linearization instability,'' in which solutions of the linearized equations need not correspond to perturbations of exact solutions of the full nonlinear theory. Note that the word ``instability'' here does not refer to some growing mode, but rather to the emergence of spurious solutions at the linearized level that do not extend to exact solutions of the full theory. The issue is pertinent in gravitational theories, where the constraint structure can depend sensitively on the background geometry \cite{fischer1973linearization,Moncrief:1975xtw,Moncrief:1976un,fischer1979initial,AltasKiraci:2018rvh}.

In this Letter, we investigate this phenomenon in electric Carroll gravity. We show that linearization about backgrounds with vanishing extrinsic curvature leads to an additional spurious propagating degree of freedom, absent in the full nonlinear theory. A Hamiltonian analysis identifies its origin: the scalar Hamiltonian constraint becomes trivial at linear order, so that the linearized theory no longer imposes a condition that is present nonlinearly. We further exhibit linearized solutions that cannot be extended to solutions of the full theory, establishing the linearization instability explicitly. By contrast, for a Carroll--Kasner background with nonvanishing extrinsic curvature, the linearized scalar constraint remains nontrivial and the degree-of-freedom count agrees with that of the nonlinear theory. Our results highlight how a background-dependent degeneration of the constraint structure can lead to spurious degrees of freedom in perturbative analyses of Carroll gravity.


\section{Carroll spacetimes}
\label{sec:2}
Carroll spacetimes in $d+1$ dimensions are geometries that carry a degenerate signature $(0,+,\ldots,+)$. To describe these spacetimes, one introduces a Carroll structure on the $(d+1)$-dimensional manifold, comprising the pair of fields $(v^\mu,h_{\mu\nu})$, where $h_{\mu\nu}$ is a symmetric tensor of rank $d$ while $v^\mu$ spans its kernel,
\begin{equation}
h_{\mu\nu}v^\nu=0\,.
\label{carr_struct_1}
\end{equation}
Both $v^\mu$ and $h_{\mu\nu}$ are invariant under local Carroll boosts, with $v^\mu$ providing the notion of time on the Carroll geometry while $h_{\mu\nu}$ acts as the spatial metric. Because $h_{\mu\nu}$ is degenerate, it has no inverse. One introduces instead a clock-form $\tau_\mu$ and a spatial inverse metric $h^{\mu\nu}$ (also referred to as the ``cometric''), which satisfy orthogonality and completeness relations,
\begin{equation}
v^\mu\tau_\mu=-1 \qquad h^{\mu\nu}\tau_\nu=0 \qquad h^{\mu\rho}h_{\rho\nu}=\delta^\mu_\nu+v^\mu\tau_\nu\,.
\label{carr_struct_2}
\end{equation}
These conditions do not fix $(\tau_\mu,h^{\mu\nu})$ uniquely: two different solutions are related by a local Carroll boost, with parameters $\lambda_\mu$ satisfying $v^\mu\lambda_\mu=0$, via
\begin{equation}
\delta_\lambda\tau_\mu =- \lambda_\mu \qquad
\delta_\lambda h^{\mu \nu}=-2h^{\rho(\mu}v^{\nu)}\lambda_\rho\,.
\label{boost-ambiguity}
\end{equation}

\subsection{Lie- and covariant derivatives}

The standard geometrical objects that can be constructed with these quantities are the Carroll acceleration $a_\mu$ and the boost-invariant extrinsic curvature $K_{\mu\nu}$,
\begin{equation}
    a_{\mu} \equiv \mathcal{L}_{v}\tau_{\mu} 
    \qquad \qquad 
    K_{\mu\nu}\equiv -\frac{1}{2}\,\mathcal{L}_{v}h_{\mu\nu} \, .
\end{equation}
Both of them are purely spatial, i.e.~$v^\mu{a}_\mu=0=v^\mu{K}_{\mu\nu}$. Here $\mathcal{L}_v$ denotes the Lie derivative with respect to $v^\mu$. The indices on transverse tensors can be raised using the cometric viz.~$a^\mu=h^{\mu\nu}{a}_\nu$ and $K^{\mu\nu}=h^{\mu\lambda}h^{\nu\rho}K_{\lambda\rho}$. The trace of the extrinsic curvature is $K\equiv{h}^{\mu\nu}K_{\mu\nu}$. Further, the boost-invariant Carrollian volume form is $e\equiv\sqrt{\det(\tau_\mu\tau_\nu+h_{\mu\nu})}$. The covariant derivative $\nabla$ on the manifold is defined with respect to the connection 
\begin{align}
\Gamma^{\rho}{}_{\mu\nu} = &- v^\rho \left(\partial_{(\mu} \tau_{\nu)} + \tau_{(\mu} a_{\nu)}\right) \label{ccc}\\
&+ \frac{1}{2} h^{\rho\lambda}\left(\partial_\mu h_{\nu\lambda} + \partial_\nu h_{\mu\lambda} - \partial_\lambda h_{\mu\nu}\right) - h^{\rho\lambda} \tau_\nu K_{\mu\lambda}\nonumber
\end{align} 
which is Carroll-compatible, i.e. $\nabla_\mu{v}^\nu=0$, $\nabla_\mu{h}_{\nu\lambda}=0$.

\subsection{Time-gauge}
The coordinate choice known as ``time-gauge'' \cite{Campoleoni:2022ebj},
\begin{equation}
\begin{split}
&v^\m\partial_\m = \frac{1}{N}\left(\partial_0-N^i\partial_i\right)\qquad \tau_\m\, \extd x^\m = -N\, \extd x^0 \\
&h_{\m\n}\,\extd x^\m \extd x^\n = g_{ij}\left(\extd x^i+N^i \extd x^0\right)\left(\extd x^j+N^j \extd x^0\right)\\
&h^{\m\n}\,\partial_\m\partial_\n = g^{ij}\,\partial_i\partial_j
\end{split}
\label{time-gauge}
\end{equation}
is convenient to parametrize the Carroll structure. Here $(N,N^i,g_{ij})$ are functions of $(x^0,x^i)$. The ambiguity in the clock-form under local Carroll boosts, Eq.~\eqref{boost-ambiguity}, has been fixed by choosing a frame where the spatial components of $\tau_\mu$ vanish. With $g^{ij}g_{jk}=\delta^i_k$, the time-gauge parametrization of the Carroll structure meets the requirements of Eqs.~\eqref{carr_struct_1} and \eqref{carr_struct_2}. 

In this gauge, one has $e=|N|\sqrt{g}$, with $g\equiv\det(g_{ij})$. Further, the purely spatial components of the Carroll-compatible connection Eq.~\eqref{ccc} become the Levi--Civita connection for $g_{ij}$ i.e.~$\Gamma^k{}_{ij}=\tfrac12g^{kl}\left(\partial_ig_{lj}+\partial_jg_{li}-\partial_l g_{ij}\right)$. We denote its associated covariant derivative with $D$.


\section{Carroll gravity}
\label{sec:3}
The Carrollian geometries discussed above arise as solutions to the equations of motion for electric or magnetic Carroll gravity. The actions for these theories can be obtained by performing a systematic $c\to 0$ expansion of the Einstein--Hilbert action \cite{Hansen:2021fxi}. The action for electric Carroll gravity arises at the leading order,
\begin{equation}
S_{\textrm{\tiny el}} = \frac{1}{16\pi G}\, \int \extd^{d+1}x\, e\left(K^{\mu\nu} K_{\mu\nu} -  K^2\right)\,.
\label{electric_action}
\end{equation}
Here $G$ is the $(d+1)$-dimensional gravitational constant. The equations of motion that follow by varying the action Eq.~\eqref{electric_action} with respect to $(v^\mu, h^{\mu\nu})$ are
\begin{subequations}
\label{electric_equations}
\begin{align}
&K^{\mu\nu}K_{\mu\nu}-K^2=0\label{constraint-1}\\
&h^{\mu\nu} \nabla_{\mu}(K_{\nu\sigma}-K h_{\nu\sigma})=0 \label{constraint-2}\\
&\mathcal{L}_v K_{\mu\nu}=-2K_\mu^{\ \sigma}K_{\sigma \nu}+K K_{\mu\nu}\,.\label{el-dynamics}
\end{align}
\end{subequations}
Equations \eqref{constraint-1} and \eqref{constraint-2} are constraints, analogous to the Hamiltonian and momentum constraints of general relativity, while Eq.~\eqref{el-dynamics} is dynamical. The absence of spatial derivative terms in the dynamical equation implies that the evolution of initial data specified at a point on an equal-time slice depends only upon $(h_{\mu\nu},K_{\mu\nu})$ at that point, signifying ultra-locality of the Carrollian theory.

The action for magnetic Carroll gravity can be obtained by a consistent truncation of the subleading term in the $c\to 0$ expansion of Einstein-Hilbert action \cite{Hansen:2021fxi},
\begin{equation}
S_{\textrm{\tiny mag}} = \frac{1}{16\pi G} \int\extd^{d+1}x\,e\left(\phi^{\mu\nu} K_{\mu\nu} + h^{\mu\nu} R_{\mu\nu}\right)
\label{magnetic_action}
\end{equation}
where $R_{\mu\nu}$ is the Ricci curvature associated with the connection Eq.~\eqref{ccc}. The field $\phi^{\mu\nu}$ is transverse, $\phi^{\mu\nu}\tau_\mu=0$, and enforces the constraint $K_{\mu\nu}=0$. Its transformation under Carroll boosts assures the invariance of the action. The remaining equations of motion that follow from Eq.~\eqref{magnetic_action} are
\begin{subequations}
\label{eq:whatever}
\begin{align}
& \tau_\mu R + \tfrac{1}{2} h^\lambda_\mu \tau_{\nu\lambda} a^{\nu} - \nabla_\nu\left(  h^{\nu \sigma}\tau_{\mu\sigma}\right) = \left( a_{\rho} - \nabla_\rho\right)\phi^{\rho}{}_\mu  \label{mag_eq_1}\\
&R_{\mu\nu} - \tfrac{1}{2} h_{\mu\nu} \left(R - \nabla_\rho a^{\rho}\right)= \frac{1}{2} v^\rho \nabla_\rho \phi_{\mu \nu} 
\label{mag_eq_2}
\end{align}
\end{subequations}
where $\tau_{\mu\nu} \equiv 2 \partial_{[\mu} \tau_{\nu]}$, $R=h^{\mu\nu} R_{\mu\nu}$ and $h^\mu_\nu \equiv h^{\mu\rho} h_{\rho\nu}$.


\section{Perturbations on a flat background}
\label{sec:4}
In this Letter, we study perturbations around fixed Carroll backgrounds $(\bar{v}^\mu,\bar{h}_{\mu\nu})$ in $d>1$ spatial dimensions. To linear order, one has
\begin{align}\label{pert-def}
v^\mu&=\bar{v}^\mu + \epsilon \, u^\mu  & h_{\mu\nu}&= \bar{h}_{\mu\nu} + \epsilon \, \sigma_{\mu\nu}\\
\nonumber
\tau_\mu&= \bar{\tau}_\mu + \epsilon \, t_\mu + \mathcal{O}(\epsilon^2) & h^{\mu\nu}&= \bar{h}^{\mu\nu} - \epsilon \, \sigma^{\mu\nu} + \mathcal{O}(\epsilon^2)
\end{align}
where $|\epsilon|\ll1$. For quantities built from the Carroll data, a bar indicates the background value, while a  superscript in parentheses denotes the order in the perturbation, e.g.\ $K_{\mu\nu}=\bar{K}_{\mu\nu}+\epsilon\,K^{(1)}_{\mu\nu}+\mathcal{O}(\epsilon^2)$. Linearized gravitational theories arise from truncation at $\mathcal{O}(\epsilon^2)$ in the action, or equivalently, at $\mathcal{O}(\epsilon)$ in the equations of motion.

To begin with, we perturb the simplest of Carrollian geometries --- the flat Carroll spacetime, where
\begin{equation}
    \bar N=1\qquad\qquad \bar N^i=0\qquad\qquad \bar g_{ij}=\delta_{ij}\, .
    \label{eq:angelinajolie}
\end{equation}
This geometry has $\bar{K}_{\mu\nu}=\bar{a}_\mu=\bar{R}_{\mu\nu}=0$. It arises as a solution to both electric and magnetic Carroll gravity. Consequently, we study perturbations to the flat Carroll background \eqref{eq:angelinajolie} in both theories. 

\subsection{Electric Carroll gravity}
\label{sec:4.1}
We start by truncating the equations of motion of electric Carroll gravity, Eq.~\eqref{electric_equations}, at linear order in $\epsilon$ about the flat Carroll background. Notably, Eq.~\eqref{constraint-1} becomes trivial, while Eqs.~\eqref{constraint-2} and \eqref{el-dynamics} yield respectively
\begin{subequations}
\label{electric_linear_flat}
\begin{align}\label{eleEOM1}
&\partial^j \partial_0 \hat{\sigma}_{ij} - \partial_i \partial_k u^k + \partial^2u_i  =0 \\
\label{eleEOM2}
& \partial_0^2\hat{\sigma}_{ij} + 2 \partial_0 \partial_{(i} u_{j)} - 2\delta_{ij} \partial_0\partial_k u^k=0 \,.
\end{align}
\end{subequations}
Here we have introduced the trace-reversed metric perturbation $\hat{\sigma}_{ij}\equiv\sigma_{ij}-\delta_{ij}\sigma$, with $\sigma\equiv\delta^{ij}\sigma_{ij}$; $\partial^2\equiv\partial^k\partial_k$, and the spatial indices are raised/lowered with Kronecker delta, viz.~$u_i=\delta_{ij}u^j$. We also made use of $u_i=-\sigma_{0i}$ and $\sigma_{00}=0$ in writing Eq.~\eqref{electric_linear_flat}, which come from linearizing the geometric constraint in Eq.~\eqref{carr_struct_1}. 

The physical content of these equations becomes transparent after fixing a gauge. Infinitesimal diffeomorphisms generated by $\epsilon\,\xi^\mu\partial_\mu$ yield, at linear order,
\begin{equation}
\delta_\xi u^\mu = - \partial_0 \xi^\mu \qquad\qquad \delta_\xi \sigma_{\mu \nu}  = \delta_{i\nu} \partial_\mu \xi^i + \delta_{i\mu} \partial_\nu \xi^i
\label{eq:whynolabel}
\end{equation}
which allows one to fix $u^i=0$ by appropriately choosing the time-dependent part of $\xi^i(x^0,x^k)$. The $\xi^0$ component could similarly be used to set $u^0=0$, but this is redundant since $u^0$ does not enter Eq.~\eqref{electric_linear_flat}. After this gauge choice, Eqs.~\eqref{eleEOM1} and \eqref{eleEOM2} simplify considerably, yielding the solution $\hat{\sigma}_{ij}=\alpha_{ij}(x^k)+x^0\,\beta_{ij}(x^k)$, with $\partial^i\beta_{ij}=0$. A residual gauge freedom remains, generated by time-independent shifts of $\xi^i$. We now decompose $\alpha_{ij}$ into scalars $\zeta$ and $\eta$, transverse vector fields $\alpha_i$ and transverse-traceless (TT) tensor $\alpha^{\textrm{\tiny TT}}_{ij}$, 
\begin{equation}
\alpha_{ij}= \alpha^{\textrm{\tiny TT}}_{ij} + \partial_i \alpha_j + \partial_j \alpha_i + (\partial_i \partial_j - \delta_{ij} \partial^2) \zeta + \delta_{ij} \eta 
\end{equation}
where $\partial^i\alpha^{\textrm{\tiny TT}}_{ij}=0=\delta^{ij}\alpha^{\textrm{\tiny TT}}_{ij}$ and $\partial^i\alpha_i=0$. The residual freedom is used to eliminate the vector and longitudinal scalar pieces by $\xi_i(x)\to- \tfrac12\partial_i\zeta-\alpha_i$. What remains are the TT tensor and trace component $\eta$. Solving for $\partial^i\beta_{ij}=0$ yields
\begin{align}\label{solution_e}
\sigma_{ij}(x^0,x^k) &= \sigma^{\textrm{\tiny TT}}_{ij} +\frac{\delta_{ij}}{1-d}\eta(x^k) + x^0 \,\partial_i \partial_j \chi(x^k)\, .
\end{align}
Here, $\sigma^{\textrm{\tiny TT}}_{ij}$ is a linear function in time and we have assumed that the perturbations vanish at spatial infinity, so that all spatial harmonic ($\partial^2f=0$) contributions arising in Eq.~\eqref{solution_e} have been set to zero. This solution  grows linearly in $x^0$; the growth is polynomial, not exponential, and follows from the ultra-local form of Eq.~\eqref{eleEOM2}. The linearized description therefore holds only for $x^0\ll1/(\epsilon|\partial_0\sigma_{ij}|)$. This growth is unrelated to the linearization instability discussed in this work.

The two scalar functions $\eta$ and $\chi$ in Eq.~\eqref{solution_e} describe a single scalar degree of freedom. Removing the gauge directions from the components of $\sigma_{ij}$ leaves $\tfrac12d(d-1)$ physical degrees of freedom for linearized electric Carroll gravity. This is one degree of freedom more than in the full nonlinear theory, which only has $\tfrac12(d+1)(d-2)$ physical degrees of freedom \cite{Sengupta:2022rbd}, the same as the number of graviton polarizations in general relativity in $d$ spatial dimensions.

\subsection{Magnetic Carroll gravity}
\label{sec:4.2}
We now turn our attention to linearizing magnetic Carroll gravity around a flat background, and consider a perturbative expansion of the Lagrange multiplier field $\phi^{\mu\nu}=\bar{\phi}^{\mu\nu}+\epsilon\, \varphi^{\mu\nu}+\mathcal{O}(\epsilon^2)$. We work in the time-gauge, where linearization of Eqs.~\eqref{mag_eq_1} and \eqref{mag_eq_2} becomes
\begin{subequations}
\label{magnetic_linear_flat}
\begin{align}\label{magEOM1}
&\partial^i \partial^j \hat{\sigma}_{ij} =0 \qquad \partial_i \varphi^{ij}= - \Gamma^{(1)i}{}_{ik} \bar\phi^{kj} -\Gamma^{(1)j}{}_{ik} \bar\phi^{ik} \\
\label{magEOM2}
&\tfrac12(\partial_0 \varphi^{ij} + \mathcal{L}_u \bar{\phi}^{ij}) = R^{(1)ij} - \delta^{ij} \partial^2 t_0
\end{align}
\end{subequations}
together with the linearized Lagrange multiplier constraint $K^{(1)}_{ij}=0$. Linearization of Eq.~\eqref{carr_struct_2} yields $t_0=u^0$. In writing Eq.~\eqref{magnetic_linear_flat}, we allowed for a non-vanishing background field $\bar{\phi}^{\mu\nu}$ that satisfies $\partial_0\bar{\phi}^{ij}=0$ and $\partial_i\bar{\phi}^{ij}=0$. It plays the role of a source in Eq.~\eqref{magnetic_linear_flat}. 

We proceed to solve these equations and isolate the physical degrees of freedom. The time-gauge fixes the Carroll boosts into diffeomorphisms, viz.~$\lambda_i=-\partial_i\xi^0$, where the transformation of the field $\phi^{\mu\nu}$ \cite{Hansen:2021fxi} becomes, under linearization
\begin{equation}\label{gaugephi}
\delta_\xi \varphi^{ij} = \mathcal{L}_\xi \bar{\phi}^{ij} - 2 (\partial^i \partial^j - \delta^{ij} \partial^2) \xi^0\, .
\end{equation}

As in the electric case, we fix $u^\mu=0$ by considering a time-dependent diffeomorphism. This simplifies the expression for the Lagrange multiplier constraint, yielding $\partial_0\sigma_{ij}=0$. After eliminating the transverse vector and longitudinal scalar components of $\sigma_{ij}$ with the residual gauge freedom in $\xi^i(x^k)$, Eq.~\eqref{magnetic_linear_flat} admits the solution
\begin{align}
\begin{split}
\sigma_{ij}(x^0,x^k)&= \sigma^{\textrm{\tiny TT}}_{ij}(x^k)\\
\varphi^{ij}(x^0,x^k) &= \psi^{ij}(x^k) - x^0  \, \partial^2 \sigma_{\textrm{\tiny TT}}^{ij}(x^k)
\end{split}
\label{sigmaphisol}
\end{align}
where $\partial_j\psi^{ij}=\bar{\phi}^{jk}(\frac12\partial^i\sigma^{\textrm{\tiny TT}}_{jk}-\delta^{im}\partial_j\sigma^{\textrm{\tiny TT}}_{mk})$ fixes the transverse vector and one scalar component of $\psi^{ij}$ in terms of a source that vanishes for $\bar{\phi}=0$.  The scalar part of $\psi^{ij}$ that survives can be removed by a suitable time-independent shift in $\xi^0$, using the transformation in Eq.~\eqref{gaugephi}. The physical content is then carried by the pair of TT tensors $\sigma^{\textrm{\tiny TT}}_{ij}$ and $\psi_{\textrm{\tiny TT}}^{ij}$, which describe $\tfrac12(d-2)(d+1)$ degrees of freedom. In contrast to the linearized electric theory, this matches the nonlinear counting.


\section{Linearization instability}
\label{sec:5}
We now argue that the spurious degree of freedom arising from the linearization of electric Carroll gravity is not limited to the flat background only, but is a generic feature when linearizing around any solution of the theory with vanishing extrinsic curvature. We employ the Dirac--Bergmann constrained Hamiltonian analysis \cite{Dirac:1996, Henneaux:1992} to make the constraint structure explicit. We then present spurious solutions of such backgrounds that establish the linearization instability.

\subsection{Hamiltonian analysis}
\label{sec:5.1}
The action for electric Carroll gravity Eq.~\eqref{electric_action} in the time-gauge Eq.~\eqref{time-gauge} reads (in units where $16\pi G=1$)
\begin{equation}
S_{\textrm{\tiny el}} = 
\int\extd^{d+1}x\, |N|\sqrt{g}\left(K^{ij} K_{ij} -  K^2\right)
\label{electric_action_2}
\end{equation}
where
\begin{equation}
K_{ij}=-\frac{1}{2N}\left(\partial_0 g_{ij}-2D_{(i} N_{j)}\right)\qquad K=g^{ij}K_{ij}\,.
\label{timegauge_Kij}
\end{equation}
We perform linearization around a background with $\bar{K}_{\mu\nu}=0$. We choose coordinates adapted to such a background, in which the $x^i$ are constant along the integral curves of $\bar{v}^\m$, so that $\bar{N}^i=0$. Such coordinates always exist locally. In this chart $\bar{K}_{ij}=0$ implies $\partial_0\bar{g}_{ij}=0$.

Using Eq.~\eqref{carr_struct_1} and the fact that the extrinsic curvature is spatial at $\mathcal{O}(\epsilon)$, we obtain $\sigma_{00}=0$, $\sigma_{0i}=-\bar{N} u_i$ and $K^{(1)}_{0\m}=0$, where spatial indices are raised/lowered with $\bar{g}_{ij}$. The only non-vanishing components of $K^{(1)}_{\m\n}$ are
\begin{equation}
   K^{(1)}_{ij}=-\frac{1}{2\bar N}\left(\partial_0\sigma_{ij}+2 \bar D_{(i}(\bar N u_{j)})\right)\,.
    \label{linear-K}
\end{equation}
The quadratic action is therefore
\begin{align}\label{eq:K0-action}
    S^{(2)}_{\textrm{\tiny el}}=
    \int\extd^{d+1}x\sqrt{\bar g}\,|\bar N|\Big(K^{(1)}_{ij}K^{(1)ij}-\big(K^{(1)}\big)^2\Big)
\end{align}
where $K^{(1)}\equiv\bar{g}^{ij}K^{(1)}_{ij}$. The dimensionality of the configuration space is $\frac{1}{2}(d+1)(d+2)$. Note that $u^0$ drops out from Eq.~\eqref{eq:K0-action}, but we will still include it in our analysis. The final counting does not depend on this choice. 

The action Eq.~\eqref{eq:K0-action} is independent of $\partial_0u^0$ and $\partial_0u^i$, leading to $d+1$ primary constraints
\begin{equation}
    \pi_0\approx0 \qquad\qquad \pi_i\approx0
    \label{prim_const}
\end{equation}
with $\pi_0$, $\pi_i$ being the momenta conjugate to $u^0$, $u^i$ respectively, while the momentum conjugate to $\sigma_{ij}$ is
\begin{equation}
    \pi^{ij}=-\operatorname{sgn}(\bar N)\,\sqrt{\bar g}\left(K^{(1)ij}-\bar g^{ij}K^{(1)}\right)\,.
\end{equation}

Since the Hessian in the $\sigma_{ij}$ sector is invertible, there are no further primary constraints beyond Eq.~\eqref{prim_const}. We now require the primary constraints to be preserved under the evolution generated by the total Hamiltonian
\begin{equation}\label{total_hamil}
    H_T^{(2)}=\int\extd^dx\left(|\bar N|\mathcal{H}_\perp^{(2)}+\bar N u^i\mathcal{H}^{(1)}_i+\z \pi_0+\zeta^i\pi_i\right)
\end{equation}
where
\begin{subequations}\label{total-hamiltonian}
    \begin{align}
        &\mathcal{H}_\perp^{(2)}=\frac{1}{\sqrt{\bar g}}\left(\pi^{ij}\pi_{ij}-\frac{1}{d-1}(\pi^{ij}\bar g_{ij})^2\right)\\
        &\mathcal{H}^{(1)}_i=2~\bar g_{ij}\bar D_k \pi^{jk}
    \end{align}
\end{subequations}
with $\pi_{ij}=\bar{g}_{ik}\bar{g}_{jl}\pi^{kl}$, and $\zeta$, $\zeta^i$ are Lagrange multipliers. Note that $\pi^{ij}$ is a tensor density of weight 1, and $D$ is extended to densities by $D_k\sqrt{g}=0$. Preservation of $\pi_0$ is automatic, $\dot\pi_0=\{\pi_0,H_T^{(2)}\}\approx0$, since $u^0$ does not appear in Eq.~\eqref{total_hamil}. Here $\{\cdot,\cdot\}$ denotes the Poisson bracket. Thus $\pi_0\approx0$ generates no secondary constraint. On the other hand, $\dot\pi_i\approx0$ gives the momentum constraints
\begin{equation}
   \mathcal{H}_i^{(1)}\approx 0\, .
\end{equation}
There are thus only $d$ secondary constraints. 

Since neither $H_T^{(2)}$ nor the constraints depend on $\sigma_{ij}$, and $\bar{g}_{ij}$ depends only on $x^i$, the secondary constraints $\mathcal{H}_i^{(1)}\approx0$ are identically preserved, and no tertiary constraints arise. The multipliers $\zeta$ and $\zeta^i$ remain undetermined. Moreover, due to above features, all constraints have strongly vanishing Poisson brackets with one another, so they are all \textit{first-class}. The counting terminates with $2d+1$ first-class constraints, leaving $\tfrac12\,d(d-1)$ physical degrees of freedom. Therefore, compared with the nonlinear count, we get one spurious degree of freedom for all solutions of electric Carroll gravity with vanishing extrinsic curvature. 

For contrast, we discuss the Carroll--Kasner background in the End Matter. This is a solution to electric Carroll gravity with $\bar{K}_{\m\n}\neq0$, where the degree of freedom count works out correctly.

\subsection{Spurious solutions}
\label{sec:5.2}
The Hamiltonian analysis above shows that the linearized theory about any solution to electric Carroll gravity that has $\bar{K}_{\m\n}=0$ carries one extra degree of freedom. This signals a linearization instability. A linearization is stable when every solution is the first-order part of a one-parameter family of exact solutions of the nonlinear theory. To showcase a spurious solution which breaks this condition, we start by expanding Eqs.~\eqref{electric_equations} to the first non-trivial order in $\epsilon$, which gives
\begin{subequations}
\begin{align}\label{Hamconstraint}
  &\big(K^{(1)}_{ij}K^{(1)ij}-(K^{(1)})^2 \big) \epsilon^2 + \mathcal{O}(\epsilon^3)=0\\
& \bar D^j\big(K^{(1)}_{jk}-K^{(1)}\,\bar g_{jk}\big) \epsilon + \mathcal{O}(\epsilon^2)=0\label{momconstraint}\\
& \partial_0 K^{(1)}_{ij}\epsilon + \mathcal{O}(\epsilon^2)=0\,.\label{linear-dynamics}
\end{align}
\end{subequations}
The Hamiltonian constraint Eq.~\eqref{Hamconstraint} is empty at linear order. This is expected from the Hamiltonian analysis, where $\pi_0\approx 0$ did not generate a secondary constraint. It first appears at $\mathcal{O}(\epsilon^2)$, where it involves only $K^{(1)}_{\m\n}$, since second-order perturbations of $h_{\m\n}$ and $v^\m$ are multiplied by $\bar{K}_{\m\n}$, which is zero. The linearized theory has only the momentum constraint Eq.~\eqref{momconstraint} and the dynamical equation \eqref{linear-dynamics}. To establish linearization instability, it thus suffices to find a solution of those equations that violates Eq.~\eqref{Hamconstraint}. 
Such a linearized solution can never be lifted to the full nonlinear theory. Since $\delta_\xi{K}^{(1)}_{\m\n}=\mathcal{L}_\xi\bar{K}_{\m\n}=0$, this obstruction is diffeomorphism invariant.

An example of a spurious solution of the linearized theory is a time-independent pure-TT mode \footnote{This counterexample is only valid in $d >2$, where TT tensors possess non-vanishing components. In $d=2$, the scalar mode $K^{(1)}_{ij} \propto\partial_i \partial_j \chi(x^k)$ provides a counterexample in the flat background.} 
\begin{equation}
     K^{(1)}_{ij}= \beta^{\textrm{\tiny TT}}_{ij}(x^k)
     \label{eq:TT-mode}
\end{equation}
where $\beta^{\textrm{\tiny TT}}_{ij}\bar{g}^{ij}=0$ and $\bar D^j\beta^{\textrm{\tiny TT}}_{ij}=0$. The corresponding $\sigma_{ij}$ and $u^i$ follow from Eq.~\eqref{linear-K}, up to linearized diffeomorphisms. Since $K^{(1)}_{ij}$ is time independent and TT, this mode solves Eq.~\eqref{linear-dynamics} and Eq.~\eqref{momconstraint}, and hence is a valid solution of the linearized theory. However, it violates the Hamiltonian constraint Eq.~\eqref{Hamconstraint} at nonlinear order, since
\begin{equation}
    K^{(1)}_{ij}K^{(1)ij}-\big(K^{(1)}\big)^2=\beta^{\textrm{\tiny TT}}_{ij} \beta^{ij}_{\textrm{\tiny TT}}\neq0 \,.
\end{equation}
Thus, the pure-TT mode cannot be lifted to a solution of the full nonlinear theory. The solutions found on the flat background in Eq.~\eqref{solution_e} with $\chi=0$ and $K^{(1)}_{ij}=-\tfrac12\partial_0\sigma^{\textrm{\tiny TT}}_{ij}$ belong to this class. 

More generally, around any solution of electric Carroll gravity with vanishing extrinsic curvature, the linearized theory exhibits an additional spurious degree of freedom. We have explicitly demonstrated the associated linearization instability for the flat Carroll background by constructing a linearized solution that cannot be extended to a solution of the nonlinear theory. 


\section{Discussion}
\label{sec:6}

In this Letter, we showed that electric Carroll gravity has a linearization instability around backgrounds with vanishing extrinsic curvature in the form of one spurious degree of freedom that is absent in the full nonlinear theory. By contrast, linearized magnetic Carroll gravity around a flat background or linearized electric Carroll gravity around backgrounds with nonvanishing extrinsic curvature (such as Carroll--Kasner) yield the correct number of physical degrees of freedom, $\tfrac12(d+1)(d-2)$. 

Interestingly, backgrounds of magnetic Carroll gravity (where $\bar{K}_{\mu\nu}=0$) are simultaneous backgrounds of electric Carroll gravity. Perhaps the most relevant Carroll backgrounds of this type are Carroll black holes \cite{Ecker:2023uwm,Ecker:2026noz}. On the other hand, if the background has $\bar{K}_{\mu\nu}\neq0$ it is not a solution of magnetic Carroll gravity but is expected to be free from linearization instabilities in electric Carroll gravity. Thus, for every possible Carroll background there is at most one type of Carroll gravity (electric or magnetic) that allows for linearized perturbations without linearization instability.

The backgrounds considered here have a natural connection to different Carroll limits of general relativistic black-hole geometries. For instance, the electric limit of a Schwarzschild black hole probes the near-singularity region \cite{deBoer:2023fnj}, which is described by a Kasner geometry with nonvanishing extrinsic curvature. The magnetic limit, in contrast, is associated with a Carrollian geometry at the horizon, for which the extrinsic curvature vanishes. These examples illustrate how backgrounds with different extrinsic-curvature properties arise in distinct Carroll limits of black-hole spacetimes.

An alternative approach to linearized electric Carroll gravity appears in \cite{OConnor:2024rku,Majumdar:2026grd}, wherein the action for the theory is obtained from a $c\to0$ limit of the Pauli--Fierz action. In particular, compared to Eq.~\eqref{eq:K0-action}, an additional term linear in $u^0$ is present in \cite{OConnor:2024rku,Majumdar:2026grd}, which enforces an additional constraint that yields the correct number of physical degrees of freedom. This piece is required by invariance under linearized diffeomorphisms that act on $u^i$ as in the relativistic theory (where $\delta_\xi{u}_i$ includes a term $\partial_i\xi^0$).  The resulting action is invariant under rigid Carroll transformations, but its gauge transformations differ from those of a perturbation of a Carroll structure $(v^\mu,h_{\mu\nu})$. If one instead takes the Carroll limit of Pauli--Fierz while maintaining Eq.~\eqref{eq:whynolabel}, the linearization instability reappears.

Finally, our results also have implications for the perturbative quantization of electric Carroll gravity. Semiclassical calculations are typically organized by expanding around a classical background and evaluating the Gaussian path integral, whose contribution is encoded in a one-loop determinant. Around backgrounds with vanishing extrinsic curvature, however, the quadratic action contains a spurious physical mode that is absent in the full nonlinear theory. A naive one-loop calculation may therefore count an unphysical fluctuation, potentially affecting the resulting partition function and its interpretation. This issue is particularly relevant to quantization around electric Carroll black-hole backgrounds and, more generally, to semiclassical calculations in which one-loop determinants encode physical spectra, such as Virasoro \cite{Giombi:2008vd,David:2009xg,Gaberdiel:2010xv} or BMS characters \cite{Barnich:2015mui,Oblak:2016eij,Campoleoni:2016vsh, Bagchi:2019unf} in three-dimensional gravity and Schwarzian partition functions in two dimensions \cite{Stanford:2017thb,Mertens:2022irh, Aggarwal:2025hji}. A consistent treatment may require retaining the nonlinear constraint structure beyond the Gaussian approximation or a suitable projection that eliminates the unphysical mode that causes the linearization instability in electric Carroll gravity.


\bigskip

\acknowledgments

\paragraph{Acknowledgments.} We thank Florian Ecker, Sachin Grover, Sucheta Majumdar, Alfredo P\'erez,  Giorgio Pizzolo and Jakob Salzer for helpful discussions. AS and PS would like to thank the organizers of the workshop \emph{``Flatspace Holography \& Carrollian Physics"} at the Indian Institute of Technology, Ropar, where this work was presented. LM is supported by a Doctoral Research Fellowship (DOC Program) granted by the OeAW. AS would like to thank TU Wien, Austria, for partial financial support for a visit during which this work was initiated. PS is supported by an IIT Kanpur Institute Assistantship. This work was supported by the Austrian Science Fund (FWF) [Grants DOI: \href{https://www.fwf.ac.at/en/research-radar/10.55776/P33789}{10.55776/P33789}, \href{https://www.fwf.ac.at/en/research-radar/10.55776/P36619}{10.55776/P36619}, \href{https://www.fwf.ac.at/en/research-radar/10.55776/PAT1871425}{10.55776/PAT1871425}] and by the Anusandhan National Research Foundation (ANRF), India [Grants: ANRF/ARGM/2025/000653/MTR and ANRF/CRG/2022/006165].

\paragraph{AI use disclosure.} The authors used the free version of \texttt{ChatGPT} (OpenAI) and \texttt{Claude Opus 5.5} (Anthropic) to assist with manuscript editing and drafting, and for calculations around the Carroll--Kasner background in the End Matter. All scientific content, calculations, results, and conclusions were independently performed and verified by the authors, who take full responsibility for the contents of the manuscript.


\bibliographystyle{fullsort}
\bibliography{review}

\newpage
\clearpage
\onecolumngrid
\section{END MATTER}
\twocolumngrid

\subsection*{Perturbations around Carroll--Kasner background}

The Carroll--Kasner background~\cite{deBoer:2023fnj} arises as the electric Carroll limit of the Schwarzschild interior. It is a solution of electric Carroll gravity, Eq.~\eqref{electric_action}, with non-vanishing extrinsic curvature, and is also relevant to BKL dynamics near spacelike singularities~\cite{Oling:2024vmq,Damour:2002et}. We show here that, in contrast to backgrounds with $\bar{K}_{\mu\nu}=0$, the linearized theory about Carroll--Kasner has the same number of physical degrees of freedom as the nonlinear theory, because its linearized Hamiltonian constraint is non-trivial. We work in $d=3$, with coordinates
$x^\mu=(t,x^i)$, $t=r^{3/2}$, $x^i=\{z,\theta,\phi\}$, where $r$ is the Schwarzschild radial coordinate in geometrized units $2MG=1$, $z$ is the Schwarzschild time coordinate, which is spacelike inside the horizon, and $\theta$ and $\phi$ are the coordinates on the unit 2-sphere. Thus $x^0=t$ and $\partial_0=\partial_t$.
\paragraph{\underline{Background}.} In the time-gauge, Eq.~\eqref{time-gauge}, the Carroll--Kasner background reads
\begin{subequations}
    \label{eq:S-bg}
\begin{align}
    \bar N&=-\frac{2}{3} & \bar e &=|\bar N|\sqrt{\bar g}=\frac{2}{3}\,t\sin\theta  \\
    \bar N^i&=0 & \bar g_{ij}\,\extd x^i\extd x^j&=t^{-2/3}\extd z^2+t^{4/3}\extd\Omega^2
\end{align}
\end{subequations}
where $\extd\Omega^2=\extd\theta^2+\sin^2\theta\,\extd\phi^2$ and Eq.~\eqref{timegauge_Kij} takes the form
\begin{equation}\label{eq:S-Kbar}
    \bar K_{ij}\,\extd x^i\extd x^j=-\frac{1}{2t^{5/3}}\,\extd z^2+t^{1/3}\,\extd\Omega^2\qquad\bar K=\frac{3}{2t}\,.
\end{equation}
To simplify expressions, we introduce the background tensors $\bar{\mathcal K}^{ij}=\bar K^{ij}-\bar K\,\bar g^{ij}$, $\bar{\mathcal S}^{ij}=\bar K^{ik}\bar K_k{}^{j}-\bar K\,\bar K^{ij}$ where $\bar K^{ij}=\bar g^{ik}\bar g^{jl}\bar K_{kl}$ and $\bar K_k^{\ j}=\bar K_{kl}\bar g^{lj}$. In terms of these objects, Eqs.~\eqref{constraint-1}-\eqref{el-dynamics} reduce to
\begin{equation}\label{eq:S-bg-eom}
    \bar K_{ij}\bar{\mathcal K}^{ij}=0=
    \bar D_j\bar{\mathcal K}^{ij}\qquad\qquad
    \partial_0\bar K^i{}_j=\bar N\bar K\bar K^i{}_j
\end{equation}
Furthermore, one can show $\bar D_j\bar{\mathcal S}^{ij}=0$ and that both $\bar{\mathcal K}^{ij}$ and $\bar{\mathcal S}^{ij}$ are covariantly constant.

\paragraph{\underline{Perturbations}.} Applying Eq.~\eqref{pert-def} we perturb $h_{ij}=\bar g_{ij}+\epsilon\,\sigma_{ij}$, $v^0=1/\bar N+\epsilon\,u^0$, $v^i=\epsilon\,u^i$ while Eq.~\eqref{carr_struct_1} fixes $h_{00}=0$ and $h_{0i}=-\epsilon\,\bar N u_i$. The inverse data in the time-gauge follow from Eq.~\eqref{carr_struct_2}, $\tau_\mu\,\extd x^\mu=\big(-\bar N+\epsilon\,\bar N^2u^0\big)\,\extd x^0+\mathcal{O}(\epsilon^2)$, $h^{0\mu}=0$, $h^{ij}=\bar g^{ij}-\epsilon\,\sigma^{ij}+\epsilon^2\,\sigma^{ik}\sigma_k{}^{j}+\mathcal{O}(\epsilon^3)$, where $\sigma^{ij}=\bar g^{ik}\bar g^{jl}\sigma_{kl}$ and $\sigma_k{}^j=\sigma_{kl}\bar g^{lj}$. The $\mathcal{O}(\epsilon^2)$ part of $h^{ij}$ must be kept, as it enters the action contracted with $\bar K_{jk}$. 

\paragraph{\underline{Quadratic action}.} Upon imposing the time-gauge on the full geometry, the action takes precisely the form given in Eq.~\eqref{electric_action_2}. We expand the measure and the Lagrangian around the background as
\begin{subequations}
\label{eq:Ka-eL-expansion}
\begin{align}
    &e=e^{(0)}+\epsilon\,e^{(1)}+\mathcal{O}(\epsilon^2)\\
    &L\equiv K_{ij}K^{ij}-K^2=\epsilon\,L^{(1)}+\epsilon^2L^{(2)}+\mathcal{O}(\epsilon^3)
\end{align}
\end{subequations}
where the zeroth-order contribution to $L$ vanishes by virtue of the background Hamiltonian constraint in Eq.~\eqref{eq:S-bg-eom}. Consequently, the $\mathcal{O}(\epsilon^2)$ contribution to the measure does not enter the quadratic action.
\begin{equation}\label{eq:Ka-action}
    \int\extd^4x\mathcal{L}^{(2)}=\frac{1}{16\pi G}\int\extd^4x\Big(e^{(0)}L^{(2)}+e^{(1)}L^{(1)}\Big).
\end{equation}
The expressions for the quantities appearing in Eq.~\eqref{eq:Ka-eL-expansion} are $e^{(0)}=\frac{2}{3}\,t\sin\theta$ and $e^{(1)}=\frac{2}{3}\,t\sin\theta\,\big(\frac{1}{2}\,\sigma+\frac{2}{3}\,u^0\big)$ with $\sigma\equiv\bar g^{ij}\sigma_{ij}$. The first- and second-order Lagrangians
\begin{align}
    L^{(1)}(K^{(1)})&=\bar K_{ij}K^{(1)ij}+\bar K^{ij}K^{(1)}_{ij}-2\bar KK^{(1)}\label{eq:Ka-L1}\\
   L^{(2)}(K^{(1,2)})&=L^{(1)}(K^{(2)})+K^{(1)}_{ij}K^{(1)ij}-\big(K^{(1)}\big)^2\label{eq:Ka-L2}
\end{align}
contain the quantities 
\begin{subequations}\label{eq:Ka-K-expansion}
\begin{align}
    K^{(1)}_{ij}&\!=\!-\frac{1}{2\bar N}\big[\partial_0\sigma_{ij}+2\bar D_{(i}\big(\bar N u_{j)}\big)-2\bar N^2u^0\bar K_{ij}\big]\label{eq:Ka-K1}\\
    K^{(1)ij}&=-2\,\sigma^{k(i}\bar g^{j)l}\bar K_{kl}+\bar g^{ik}\bar g^{jl}K^{(1)}_{kl}\label{eq:Ka-K1-up}\\
    K^{(1)}&=-\sigma^{ij}\bar K_{ij}+\bar g^{ij}K^{(1)}_{ij}\label{eq:Ka-K1-tr}\\
    K^{(2)}_{ij}&=-\frac{1}{2}\,\big(\mathcal{L}_u\sigma\big)_{ij}\label{eq:Ka-K2}\\
    K^{(2)ij}&=\sigma^{ik}\sigma^{jl}\bar K_{kl}+2\,h^{(2)k(i}\bar g^{j)l}\bar K_{kl}-2\,\sigma^{k(i}\bar g^{j)l}K^{(1)}_{kl}\nonumber\\ &\quad+\bar g^{ik}\bar g^{jl}K^{(2)}_{kl}\label{eq:Ka-K2-up}\\
    K^{(2)}&=h^{(2)ij}\bar K_{ij}-\sigma^{ij}K^{(1)}_{ij}+\bar g^{ij}K^{(2)}_{ij}\label{eq:Ka-K2-tr}
\end{align}
\end{subequations}
where $\mathcal{L}_u$ is the Lie derivative along $u^\m$. In contrast to backgrounds with vanishing extrinsic curvature, $\bar K_{ij}=0$, the temporal perturbation $u^0$ now contributes to the quadratic action through the first-order extrinsic curvature and the measure.

\paragraph{\underline{Momenta and primary constraints}.} The momentum conjugate to $\sigma_{ij}$, $\pi^{ij}=\partial\mathcal{L}^{(2)}/\partial\dot\sigma_{ij}$, is given by
\begin{equation}\label{eq:Ka-momenta}
    \pi^{ij}=\frac{\sqrt{\bar g}}{16\pi G}\Big(K^{(1)ij}-K^{(1)}\,\bar g^{ij}+\bar K\,\sigma^{ij}+\frac{1}{2}\,\sigma\,\bar{\mathcal K}^{ij}\Big)
\end{equation}
whereas the momenta conjugate to $u^0$ and $u^i$ vanish, giving rise to the four primary constraints
\begin{equation}\label{eq:Ka-primary}
    \pi_0\approx0\qquad\qquad \pi_i\approx0\,.
\end{equation}
There are no further primary constraints since
the Hessian $\partial^2\mathcal{L}^{(2)}/\partial \dot\sigma_{ij}\partial \dot\sigma_{kl}=\sqrt{\bar g}/(32\pi G |\bar N|)(\bar g^{i(k}\bar g^{l)j}-\bar g^{ij}\bar g^{kl})$ is invertible.  Inverting Eq.\eqref{eq:Ka-momenta} yields $K^{(1)}_{ij}=(16\pi G)/\sqrt{\bar g}\big(\pi_{ij}-\frac{1}{2}\,\bar g_{ij}\pi\big)-\frac{1}{2}\,\sigma^{kl}\bar K_{kl}\,\bar g_{ij}-\bar K\,\sigma_{ij}-\frac{1}{2}\,\sigma\,\bar{\mathcal K}_{ij}+2\,\bar K^k{}_{(i}\sigma_{j)k}$, with $\pi\equiv\bar g_{ij}\pi^{ij}$, $\pi_{ij}=\bar g_{ik}\bar g_{jl}\pi^{kl}$, and the velocities follow from Eq.\eqref{eq:Ka-K1}, $\dot\sigma_{ij}=-2\bar N K^{(1)}_{ij}-2\bar D_{(i}\big(\bar N u_{j)}\big)+2\bar N^2u^0\,\bar K_{ij}$. The non-vanishing Poisson brackets are
\begin{subequations}
\label{eq:Ka-PB}
\begin{align}
    \{\sigma_{ij}(x),\,\pi^{kl}(y)\}&=\delta^{(k}_{i}\delta^{l)}_{j}\,\delta^{(3)}(x-y)\\
    \{u^0(x),\,\pi_0(y)\}&=\delta^{(3)}(x-y)\\
    \{u^i(x),\,\pi_j(y)\}&=\delta^i_j\,\delta^{(3)}(x-y)\,.
\end{align}
\end{subequations}

\paragraph{\underline{Hamiltonian and secondary constraints}.} The canonical Hamiltonian density, $\mathcal{H}^{(2)}_c=\pi^{ij}\dot\sigma_{ij}-\mathcal{L}^{(2)}=|\bar N|\,\mathcal{H}^{(2)}_\perp+\bar N^2u^0\,\mathcal{H}^{(1)}_\perp+\bar N u^i\,\mathcal{H}^{(1)}_i$ contains the expressions
\begin{align}
    \mathcal{H}^{(1)}_\perp&=2\bar K_{ij}\pi^{ij}+\frac{\sqrt{\bar g}}{8\pi G}\,\bar{\mathcal S}^{ij}\sigma_{ij}\label{eq:Ka-H1perp}\\
    \mathcal{H}^{(1)}_i&=2\,\bar g_{ij}\bar D_k\pi^{jk}+\frac{\sqrt{\bar g}}{16\pi G}\,\bar{\mathcal K}^{jk}\big(2\bar D_j\sigma_{ik}-\bar D_i\sigma_{jk}\big)\label{eq:Ka-H1i}
\end{align}
\begin{multline}
    \mathcal{H}^{(2)}_\perp=\frac{16\pi G}{\sqrt{\bar g}}\Big(\pi^{ij}\pi_{ij}-\frac{1}{2}\,\pi^2\Big)
    +\frac{\sqrt{\bar g}}{16\pi G}\Big(\bar{\mathcal K}^{ik}\bar{\mathcal K}^{jl}\sigma_{ij}\sigma_{kl}\\
    -\frac{1}{2}\big(\bar{\mathcal K}^{ij}\sigma_{ij}\big)^2-\sigma\,\bar{\mathcal S}^{ij}\sigma_{ij}\Big)
    +4\bar K^k{}_j\,\sigma_{ik}\pi^{ij}-2\bar K\,\sigma_{ij}\pi^{ij}\\
    -\sigma\,\bar K_{ij}\pi^{ij}-\pi\,\bar K^{ij}\sigma_{ij}+\bar K\,\pi\,\sigma\,.\label{eq:Ka-H2perp}
\end{multline}
For vanishing background extrinsic curvature, $\bar K_{ij}=0$, the quantity $\mathcal{H}^{(1)}_\perp$ vanishes identically, and $\mathcal{H}^{(1)}_i$ and $\mathcal{H}^{(2)}_\perp$ reduce to their counterparts in the main text. Including the primary constraints with Lagrange multipliers $\zeta$ and $\zeta^i$, the total Hamiltonian is $H^{(2)}_T=\int\extd^3x\,\mathcal{H}^{(2)}_T$ with
\begin{equation}\label{eq:Ka-HT}
    \mathcal{H}^{(2)}_T=|\bar N|\,\mathcal{H}^{(2)}_\perp+\bar N^2u^0\,\mathcal{H}^{(1)}_\perp+\bar N u^i\,\mathcal{H}^{(1)}_i\\
    +\zeta\,\pi_0+\zeta^i\pi_i\,.
\end{equation}
Preservation of the primary constraints gives $\dot\pi_0=\{\pi_0,H^{(2)}_T\}=-\delta H^{(2)}_T/\delta u^0=-\bar N^2\,\mathcal{H}^{(1)}_\perp$ and $\dot\pi_i=\{\pi_i,H^{(2)}_T\}=-\delta H^{(2)}_T/\delta u^i=-\bar N\,\mathcal{H}^{(1)}_i$. In contrast to backgrounds with $\bar K_{\mu\nu}=0$, the first condition is not empty. The coefficient of $\pi^{ij}$ in $\mathcal{H}^{(1)}_\perp$ is $2\bar K_{ij}$, which is non-vanishing, so the linearized Hamiltonian constraint is a genuine secondary constraint. Together with the three linearized momentum constraints, this gives the four secondary constraints
\begin{equation}\label{eq:Ka-secondary-list}
    \mathcal{H}^{(1)}_\perp\approx0\qquad\qquad \mathcal{H}^{(1)}_i\approx0\,.
\end{equation}

\paragraph{\underline{Constraint algebra.}} The secondary constraints do not depend on $u^0$ and $u^i$, so the primary constraints commute with all constraints. The secondary constraints Eq.~\eqref{eq:Ka-H1perp} and \eqref{eq:Ka-H1i} are linear in $\sigma_{ij}$ and $\pi^{ij}$, so by Eq.~\eqref{eq:Ka-PB} their non-trivial brackets are,
\begin{subequations}
\label{eq:Ka-algebra}
\begin{align}
    & \{\mathcal{H}^{(1)}_i(x),\mathcal{H}^{(1)}_\perp(y)\}=-\frac{\sqrt{\bar g}}{16\pi G}\Big[2\bar K_{kl}\bar{\mathcal K}^{kl}\,\partial^x_i\delta^{(3)}(x-y)\nonumber\\
    &\qquad+\Big(\partial_i\big(\bar K_{kl}\bar{\mathcal K}^{kl}\big)+4\bar K_{il}\bar D_k\bar{\mathcal K}^{lk}\Big)\delta^{(3)}(x-y)\Big]\\
    &\{\mathcal{H}^{(1)}_i(x),\mathcal{H}^{(1)}_j(y)\}=2\Big[\big(\bar g_{ij}\mathcal{M}^l\big)(x)+\big(\bar g_{ij}\mathcal{M}^l\big)(y)\Big]\partial^x_l\nonumber\\
    &\qquad \delta^{(3)}(x-y)+2\mathcal{M}^l\big(\partial_j\bar g_{il}-\partial_i\bar g_{jl}\big)\delta^{(3)}(x-y)
\end{align}
\end{subequations}
where $\mathcal{M}^l\equiv\sqrt{\bar g}/(16\pi G)\,\bar D_k\bar{\mathcal K}^{lk}$ and background quantities without an explicit argument are evaluated at $x$. The bracket $\{\mathcal{H}^{(1)}_\perp(x),\mathcal{H}^{(1)}_\perp(y)\}$ vanishes trivially, since $\mathcal{H}^{(1)}_\perp$ contains no spatial derivatives. The two non-trivial brackets displayed above are linear in $\bar K_{kl}\bar{\mathcal K}^{kl}$, $\bar D_k\bar{\mathcal K}^{lk}$ and their derivatives. They therefore vanish by the background constraints Eq.~\eqref{eq:S-bg-eom}. Hence all constraints have vanishing brackets with one another.

\paragraph{\underline{Tertiary constraints.}} The linearized constraints depend explicitly on $x^0$ through the background, so their time evolution $\dot{\mathcal{H}}^{(1)}_\perp=\partial_0\mathcal{H}^{(1)}_\perp+\{\mathcal{H}^{(1)}_\perp,H^{(2)}_T\}$ and $\dot{\mathcal{H}}^{(1)}_i=\partial_0\mathcal{H}^{(1)}_i+\{\mathcal{H}^{(1)}_i,H^{(2)}_T\}$ contains $\partial_0$ acting on the background at fixed $\sigma_{ij}$ and $\pi^{ij}$. The primary constraints commute with $\mathcal{H}^{(1)}_\perp$ and $\mathcal{H}^{(1)}_i$, and the brackets among the linearized constraints vanish by Eq.~\eqref{eq:Ka-algebra}. Hence only the term $|\bar N|\,\mathcal{H}^{(2)}_\perp$ in Eq.~\eqref{eq:Ka-HT} contributes to the brackets. The background satisfies $\partial_t\bar g_{ij}=-2\bar N\,\bar K_{ij}$, $\partial_t\bar K^i{}_j=\bar N\bar K\,\bar K^i{}_j$, and $\bar D_k\bar K_{ij}=0$, so the Christoffel symbols of $\bar g_{ij}$ are independent of $x^0$. Using these results together with Eqs.~\eqref{eq:Ka-PB}, \eqref{eq:Ka-H1perp}-\eqref{eq:Ka-H2perp}, and Eqs.~\eqref{eq:Ka-algebra} yields $\dot{\mathcal{H}}^{(1)}_\perp=0=\dot{\mathcal{H}}^{(1)}_i$. Hence no tertiary constraints arise, and the multipliers $\zeta$ and $\zeta^i$ remain undetermined.

\paragraph{\underline{Degrees of freedom.}} The configuration variables are $\sigma_{ij}$, $u^0$ and $u^i$, so the configuration space is ten-dimensional. The constraint algorithm terminates with the four primary constraints Eq.~\eqref{eq:Ka-primary} and the four secondary constraints Eq.~\eqref{eq:Ka-secondary-list}, since no tertiary constraints arise. By Eq.~\eqref{eq:Ka-algebra}, all eight constraints are first class. Denoting by $N_{\rm FC}$ and $N_{\rm SC}$ the numbers of first- and second-class constraints, the number of physical degrees of freedom of the linearized theory is
\begin{equation}\label{eq:Ka-counting}\begin{split}
    &n_{\rm config}=10\qquad N_{\rm FC}=8\qquad N_{\rm SC}=0
    \\
    &\Longrightarrow\quad
    n^{\rm lin}_{\rm phys}=n_{\rm config}-N_{\rm FC}-\frac{1}{2}\,N_{\rm SC}=2\,.
    \end{split}
\end{equation}
This coincides with the number of physical degrees of freedom of the nonlinear theory in four spacetime dimensions,
\begin{equation}\label{eq:Ka-dof-match}
    n^{\rm lin}_{\rm phys}=n_{\rm phys}=\frac{(d+1)(d-2)}{2}\bigg|_{d=3}=2\,.
\end{equation}
Linearizing about backgrounds with $\bar K_{\mu\nu}=0$ instead gives $\frac{1}{2}d(d-1)=3$, one more than the nonlinear theory, because there the linearized Hamiltonian constraint vanishes identically. Here $\mathcal{H}^{(1)}_\perp$ is non-trivial because $\bar K_{ij}\neq0$, and it supplies the missing first-class constraint. We thus expect the Carroll--Kasner background to be linearization stable, although a proof would require showing that the linearized constraint map is surjective in a suitable function space~\cite{fischer1973linearization}.

\end{document}